\documentclass[a4paper,11pt]{article}
\usepackage[margin=1in]{geometry}

\usepackage[T1]{fontenc}
\usepackage{lmodern}
\usepackage{amsmath,amssymb,amsthm,mathtools}
\usepackage{microtype,enumitem}
\usepackage{todonotes}

\usepackage[dvipsnames]{xcolor}
\usepackage[colorlinks=true,citecolor=MidnightBlue,linkcolor=MidnightBlue,
urlcolor=MidnightBlue,pdftitle={A Subexponential-Time Algorithm for the Traveling Salesperson Problem}]{hyperref}

\usepackage[maxbibnames=999, giveninits=false, useprefix]{biblatex}
\usepackage[noend]{algorithmic}
\usepackage[boxed]{algorithm}
\usepackage{thmtools} 
\usepackage{thm-restate}
\makeatletter
\g@addto@macro\fst@algorithm{\def\@fs@mid{\kern6pt}}
\makeatother

\newcommand{\algcomment}[1]{\colorbox{black!10}{#1}}
\newcommand{\LineIf}[2]{ \STATE \algorithmicif\ {#1}\ \algorithmicthen\ {#2} }

\newtheorem{theorem}{Theorem}[section]

\newtheorem{lemma}[theorem]{Lemma}

\newtheorem{claim}[theorem]{Claim}
\newcommand{\OPT}{\mathrm{OPT}}
\newcommand{\cA}{\mathcal A}
\newcommand{\cD}{\mathcal D}
\newcommand{\cE}{\mathcal E}
\newcommand{\cI}{\mathcal I}
\newcommand{\cJ}{\mathcal J}
\newcommand{\cR}{\mathcal R}
\newcommand{\F}{\mathcal F}
\newcommand{\cU}{\mathcal U}

\newcommand{\ZZ}{\mathbb Z}
\newcommand{\GF}{\mathbb F_2}
\newcommand{\bits}{\{0,1\}}

\newcommand{\uhc}{{\normalfont\scshape Undirected Hamiltonicity}}
\newcommand{\hc}{{\normalfont\scshape Hamiltonicity}}
\newcommand{\tsp}{{\normalfont\scshape TSP}}

\newcommand{\CSP}{\textsc{CSP}}
\usepackage{stmaryrd}
\newcommand{\ind}[1]{\llbracket #1\rrbracket}
\newcommand{\eps}{\varepsilon}
\newcommand{\defeq}{\coloneqq}
\newcommand{\poly}{\operatorname{poly}}

\setlist{itemsep=2pt,topsep=5pt}
\title{\bfseries A Subexponential-Time Algorithm for the\\
	Traveling Salesperson Problem\thanks{All authors are supported by the project COALESCE (``Combinatorially and algebraically decomposing search spaces'') that has received funding from the European Research Council (ERC), grant agreement No 101171685.}}
 
\usepackage[affil-sl]{authblk}
\author{Afrouz {Jabal Ameli}}
\author{Niklas Mohrin}
\author{Jesper Nederlof}
\author{Shengzhe Wang}
\affil{Utrecht University}
\date{}
\begin{document}
	\maketitle
	\begin{abstract}
		We give a randomized algorithm that takes as input a directed graph $G$ on $n$ vertices
		with integer edge weights given in binary, and finds with constant probability a minimum weight
		Hamiltonian cycle of $G$ in $O^*(2^{o(n)})$ time.
        The main new ingredient is a reduction from a weighted version of a sparse Boolean Constraint Satisfaction Problem to its corresponding unweighted version, for which the refutation of the Exponential Time Hypothesis by Anthropic and OpenAI implies a subexponential-time algorithm.      
	\end{abstract}
	
	\section{Introduction}
	In the \textsc{Traveling Salesperson Problem} (\tsp), one is given a directed graph $G\defeq (V,E)$ and a weight function $w:E\to\ZZ_{\geq 0}$.
    We may assume without loss of generality that all edge weights are non-negative since we can add the same constant to every edge.
    The objective is to find a Hamiltonian cycle $S \subseteq E$ that minimizes the total weight $w(S)$, where we denote $w(X)\defeq \sum_{e\in X}w(e)$ for $X\subseteq E$.

    Let $n\defeq |V|$ be the number of vertices.
    In the 1960s, Bellman~\cite{bellman} and Held and Karp~\cite{hk} gave a dynamic programming algorithm for \tsp{} that uses $O^*(2^n)$ time.\footnote{Here the $O^*$ notation suppresses factors polynomial in the input size, where the weights are represented in binary. Formally, $O^*(T) = O(T \cdot \poly(n, \log(2 + W)))$, where $W$ is a bound on the input weights.}
    Since then, it has been an open question to find an algorithm solving \tsp{} in time $O^*((2-\varepsilon)^n)$, for some $\varepsilon >0$.

    In the special case that $w$ is constant on all edges, \tsp{} reduces to the (\textsc{Undirected}) \hc{} problem: Given an (un)directed graph, does it have a Hamiltonian cycle? For \uhc{}, Bj\"orklund~\cite{Bjorklund2014} gave a randomized $O^*(1.657^n)$-time algorithm, and for general \hc{} a randomized $O^*(1.9133^n)$-time algorithm was found only recently by Koana and Kumabe~\cite{KoanaKumabe2026}. These algorithms do not extend to \tsp{} since they rely on some algebraic cancellations which do not work in the weighted setting of \tsp{} since the min-sum semiring does not have an additive inverse.

    However, the recent refutation of the Exponential Time Hypothesis by OpenAI~\cite{OpenAI2026} and Anthropic~\cite{Anthropic2026}, which gives a subexponential-time algorithm for \textsc{$3$-CNF SAT}, indicated that problems such as \hc{} and \tsp{} may also have subexponential-time algorithms, although this was not immediate from their results. The main obstacle was that, by the sparsification lemma of \textcite{ipz}, \textsc{$3$-CNF SAT} instances on $n$ variables can be assumed to be represented with $O(n \log n)$ bits, whereas for \hc{} such a sparsification was not known. Hence, a reduction from \hc{} to \textsc{$3$-CNF SAT} that would allow us to conclude a subexponential-time algorithm for \hc{} from the results of~\cite{Anthropic2026,OpenAI2026} would require such sparsification for \hc{} as well. And indeed, such a reduction from \hc{} to a subexponential number of instances of \hc{} on sparse graphs is presented in~\cite{kkn} and concurrently in~\cite{alsx}. \Textcite{kkn} observed that the sparsification extends to \tsp{} as well.
    
    Hence by this reasoning, to obtain a subexponential-time algorithm for \tsp{} it suffices to extend the subexponential-time algorithms from~\cite{Anthropic2026,OpenAI2026} to a weighted setting where each variable has a weight (represented in binary) and we want to find a satisfying assignment that minimizes the sum of the weights of all variables set to $1$. Such an algorithm is not immediate as the algorithms of~\cite{Anthropic2026,OpenAI2026} heavily depend on algebraic cancellation. Nevertheless, we show how to reduce the weighted case to the unweighted case in subexponential time. We now formally state the new CSP algorithm for a weighted extension of a version of the results from~\cite{Anthropic2026,OpenAI2026}, as it was used in~\cite{kkn}.

    \paragraph{A subexponential-time algorithm for Boolean CSP with weighted variables.}
	A Boolean \CSP{} instance $\mathcal{I} = ((x_i)_{i\in [N]}, (S_{i}, f_i)_{i \in [p]})$ has $N$ variables $x_1,\ldots,x_N$ and $p$ constraints.
	The $i$-th constraint is a pair $(S_i,f_i)$, where $\emptyset\ne S_i\subseteq [N]$ and $f_i:\bits^{S_i}\to\bits$. We call $S_i$ the scope of this constraint and $|S_i|$ its \emph{arity}.
    We assume that each constraint can be evaluated in $N^{O(1)}$ time,
	$|S_i|\le N^{9/10}$ for each $i\in[p]$, and $\sum_i |S_i|=O(N)$.
    We refer to an instance satisfying these assumptions as a \emph{sparse CSP}.
    Suppose that, additionally, we are given a \emph{weight} $w_i$ for each variable which can be thought of as the cost to set it to $1$, and we are interested in minimizing the costs of a satisfying assignment.
    Our main technical result reads as follows:\footnote{All logarithms in this paper are base two logarithms unless indicated otherwise.}

     \begin{restatable}{theorem}{maincsp}\label{csp}
		Given a sparse CSP on $N$ variables and integer weights $w_1,\ldots,w_N \in \{0,\ldots,W\}$, we can find with constant probability a satisfying assignment minimizing $\sum_{i=1}^{N}w_i x_i$ in time
		\[
		O^*\!\left(2^{O\left(
			\frac{N\log\log N}{(\log N)^{1/18}}
			\right)}\right).
		\]
	\end{restatable}
	
    \paragraph{TSP in subexponential time.}

    Equipped with Theorem~\ref{csp}, a subexponential-time algorithm for \tsp{} follows relatively easily: we need a refinement of the sparsification lemma from~\cite{kkn} that reduces the sparsity even more. Its proof is a small adaptation of the proof from~\cite{kkn}. Then the sparse variant of \tsp{} can be reduced to the weighted version of Boolean CSP with the reduction of~\cite{kkn}, with the small change that we need to extract the assignments of individual variables to process the weights. Combining all of these, we obtain the following result:	
	\begin{theorem}\label{tsp}
        There is a randomized algorithm that solves the \tsp{} with constant probability in \(O^*\!\left(2^{O\!\left(\frac{n\log\log n}{(\log n)^{1/36}}\right)}\right)\) time.
	\end{theorem}
	
\subsection{Our approach towards Theorem~\ref{csp}}
We reveal the binary representation of the weights one bit at a time, starting with the most significant bit.
Let $\OPT_j$ denote the optimum after round $j$ in which we revealed $j$ bits of each weight, and let $w^{(j)}:[N]\rightarrow \mathbb{N}$ be obtained by only considering these $j$ most significant bits.
Revealing the next bit doubles the weight of each assignment and then increases it by at most $N$.
Hence $2\OPT_j\leq\OPT_{j+1}\leq 2\OPT_j+N$.

Call a satisfying assignment \emph{approximately optimal} if its weight is within $N$ of the optimum.
It is easy to see that every approximately optimal assignment in round $j+1$ was also approximately optimal in round $j$.

If we had a way to modify our CSP such that all satisfying assignments are approximately optimal in round $j$, we can compute $\OPT_{j+1}$ by taking all weights modulo $3N+1$:\footnote{Our actual modulus is larger than in this simplification.} With respect to the weight function $w^{(j+1)}$, all assignments that are approximately optimal in round $j$ have a weight in the interval $\{2\OPT_j,\ldots,2\OPT_j+3N\}$.

The main idea is to represent all approximately optimal assignments by a short list of vectors that still have the property of having few distinct weights with respect to the weight function $w^{(j)}$.
We achieve this as follows: 
Each vector in this short list is the coordinate-wise sum of $K$ approximately optimal assignments, and it represents \emph{every} assignment that is part of a decomposition of the vector into $K$ assignments. 
We build a \CSP{} instance that restricts the set of satisfying solutions to only assignments represented in this way. 
It can be shown that they are all still roughly approximately optimal. 
As mentioned above, for such a CSP we can exactly determine $\OPT_{j+1}$, and to prepare for the next round we show one can also compute the corresponding short list of vectors representing approximately optimal solutions.

Such a list can be made to be very small when $K$ (which we will choose to be poly-logarithmic in $N$) grows, which can be shown by a standard ``covering'' argument in additive combinatorics, and this can be made algorithmic with sampling methods. 
Related arguments using additive combinatorics also have been used in reductions of \textcite{Fischer2026} for all-pairs shortest paths and of \textcite{FischerJinXu2026} for $(\min,+)$-convolution.
Both reductions greedily cover an explicit set of integers by a few translates of a subset that can be mapped to smaller integers while preserving the order of pairwise sums.

\paragraph{Organization.}
In Section~\ref{sec:weighted} we prove Theorem~\ref{csp}, in
Section~\ref{sec:sparse} we give the sparsification algorithm, which we use in Section~\ref{sec:tour} to prove Theorem~\ref{tsp}.

\section{Optimizing a linear objective over a CSP}\label{sec:weighted}
We prove Theorem~\ref{csp}, which we first restate for convenience:
\maincsp*

We crucially rely on the following result for the unweighted case:
	
\begin{theorem}[Reformulation of~\cite{Anthropic2026,OpenAI2026}, following Theorem~2.2 of~\cite{kkn}]\label{thm:unw}
There is an algorithm that solves a sparse CSP on $n$ variables in time $2^{O(n/\sqrt{\log n})}$.
\end{theorem}
If the instance $\cI$ given in the theorem is infeasible we return $\infty$ (since minimizing over the empty set results in $\infty$).
Pad the weights with leading zeros to the same length $\ell\defeq\lceil\log(W+1)\rceil$.

We view the weights as a function $w:[N]\to\ZZ_{\geq 0}$ with $w(i)\defeq w_i$.\footnote{By variable complementation, we can assume all weights are non-negative.}
Define $\F\subseteq\bits^N$ to be the set of satisfying assignments of $\cI$. 
Write $w^{(j)}(i)$ for the integer given by the first $j$ bits of $w(i)$, starting at the most significant bit. For $0\le j\le\ell$, define
\[
  w^{(j)}(\mathbf{x})\defeq\sum_{i=1}^N w^{(j)}(i)x_i,\qquad
  \OPT_j\defeq\min_{\mathbf{x}\in\F}w^{(j)}(\mathbf{x}),\qquad
  \cA_j\defeq\{\mathbf{x}\in\F:w^{(j)}(\mathbf{x})\le \OPT_j+N\}.
\]
Intuitively, $\OPT_j$ is the minimum value with respect to weight function $w^{(j)}$ and $\cA_j$ are all solutions that are approximately minimum. Initially $\OPT_0=0$ and $\cA_0=\F$. 
Our algorithm will iterate rounds $j=0,\ldots,\ell$ and computes in round $j$ the value $\OPT_{j+1}$ and a small representation of $\cA_{j+1}$.
To see that $\cA_{j+1}$ helps in round $j+1$, first observe the following:
\begin{lemma}\label{lem:nested}
For every $0\le j<\ell$ we have
\[
2\OPT_j\le \OPT_{j+1}\le 2\OPT_j+N \qquad\text{and}\qquad \cA_{j+1}\subseteq \cA_j.
\]
\end{lemma}
\begin{proof}
For each $\mathbf{x}\in\F$, the next bit gives $2w^{(j)}(\mathbf{x})\le w^{(j+1)}(\mathbf{x})\le 2w^{(j)}(\mathbf{x})+N$.
Taking minima proves the first assertion. 
For $\mathbf{x}\in\cA_{j+1}$, by the definition of $\cA_{j+1}$ and the first assertion, we obtain
\[
2w^{(j)}(\mathbf{x})\le w^{(j+1)}(\mathbf{x}) \le \OPT_{j+1}+N\le 2\OPT_j+2N.
\]
Thus $w^{(j)}(\mathbf{x})\le \OPT_j+N$, implying $\mathbf{x}\in\cA_j$, as required.
\end{proof}
If we can use $\cA_j$ in round $j+1$ to modify the CSP instance such that any satisfying assignment is in $\cA_j$, we can only encounter $O(N)$ distinct values as the weight of satisfying assignments, since $2\OPT_j \leq w^{(j+1)}(\mathbf{x}) \leq 2\OPT_j+ 3N$ for any $\mathbf{x} \in \cA_j$. An easy extension of Theorem~\ref{thm:unw} then finds a minimum weight solution of such sparse CSP instances with such limited weight range in subexponential time.

But since $\cA_j$ can be of size $2^{\Omega(N)}$ we cannot store $\cA_j$ explicitly, let alone encode it into a sparse CSP. Hence we first discuss how to represent it more efficiently.

\subsection{Efficient representations of the approximately optimal solutions $A_j$}
\label{sec:representation}

For a family $\mathcal{E} \subseteq \mathbb{Z}^N$ of integer vectors and integer $k>0$, define the \emph{$k$-fold sumset} of $\mathcal{E}$ as
\[
    k\mathcal{E} \defeq \{\mathbf{a}_1 + \cdots + \mathbf{a}_k : \mathbf{a}_1,\ldots,\mathbf{a}_k \in \mathcal{E}\}.
\]
Also, put $0\mathcal E\defeq\{\mathbf 0\}$.
If $\cE\subseteq \{0,1\}^N$, we define the following subset of $\mathcal{E}$ for $k\ge 1$ and $\mathbf{a} \in \{0,\ldots,k\}^N$:
\[
   \cR_\cE(\mathbf{a},k)\defeq\{\mathbf{x}\in\cE:\mathbf{a}-\mathbf{x}\in(k-1)\cE\}.
\]
When $k$ and $\cE$ are clear from the context, we informally say that $\mathbf{a}$ \emph{represents} $\mathbf{x}$ if $\mathbf{x} \in \cR_\cE(\mathbf{a},k)$.
Note that, for example, if every assignment in $\F$ has its complement in $\F$,
then $\cR_\F(\mathbf 1,2)=\F$. Hence, a single vector can represent exponentially many assignments.
Let $t\ge 2$ and $K\defeq t^2$ be integer parameters with $t\le(\log N)^{O(1)}$ that are fixed throughout this section. We will set them later. 
In each round $1\le j<\ell$ we are given $\OPT_j$ and $A'_{j}$ and we compute the integer $\OPT_{j+1}$ and a family $\mathcal{A}'_{j+1}$ satisfying
\begin{equation}\label{eq:inv}
    \cA_{j+1}\subseteq\bigcup_{\mathbf{a}\in \cA'_{j+1}}\cR_\F(\mathbf{a},K)
    \qquad\text{and}\qquad
    \mathcal{A}'_{j+1}\subseteq K\mathcal{A}_{j+1}
\end{equation}
For the initial round we use $\cA'_0\defeq\{\star\}$ with
$\cR_\F(\star,K)\defeq\F$.

A vector in $K\cA_j$ may also represent assignments outside $\cA_j$.
The second inclusion in~\eqref{eq:inv} lets us bound their weights. The following lemma shows that all represented assignments (i.e.\ elements from $\cR_\F(\mathbf{a},K)$) still have the mentioned useful property of $\cA_j$ that they do not deviate much from the optimum.

\begin{lemma}\label{lem:slack}
Let $0\le j\le\ell$ and let $\mathbf{a}\in K\F$ satisfy $w^{(j)}(\mathbf{a})\le K(\OPT_j+N)$.
Then every $\mathbf{x}\in\cR_\F(\mathbf{a},K)$ satisfies
\[
    0\le w^{(j)}(\mathbf{x})-\OPT_j\le KN.
\]
The same conclusion holds for $j=0$ and $\mathbf{a}=\star$,
where $\cR_\F(\star,K)\defeq\F$.
\end{lemma}
\begin{proof}
Since $\mathbf{x}\in\F$, we have $w^{(j)}(\mathbf{x})\ge \OPT_j$.
Moreover, since $\mathbf{a}-\mathbf{x}\in(K-1)\F$, there exist $\mathbf{x}_1,\ldots,\mathbf{x}_{K-1}\in\F$ such that $\mathbf{a}-\mathbf{x}=\sum_{i=1}^{K-1}\mathbf{x}_i$.
Thus, by linearity,
\begin{align*}
    w^{(j)}(\mathbf{x})
    &= w^{(j)}(\mathbf{a})-\sum_{i=1}^{K-1}w^{(j)}(\mathbf{x}_i)\\
    &\le w^{(j)}(\mathbf{a})-(K-1)\OPT_j\\
    &\le K(\OPT_j+N)-(K-1)\OPT_j=\OPT_j+KN. \qedhere
\end{align*}
\end{proof}

\subsection{Encoding a representation as a CSP}
For a CSP $\cJ$ on $n\ge N$ variables, we distinguish its first $N$ variables and define
\[
  \F(\cJ)\defeq\{\mathbf{x}\in\bits^N:
      \exists\,\mathbf{y}\in\bits^{n-N}
      \text{ such that }(\mathbf{x},\mathbf{y})
      \text{ satisfies }\cJ\}.
\]
In particular, $\F(\cI)=\F$. All sumsets and representations in this section use these projected assignments.
The following lemma allows us to filter assignments whose weight lies in a prescribed interval.


\begin{lemma}[Selecting assignments of prescribed weight]\label{lem:membership}
Let $0\le j<\ell$ and let $\mathbf{a}$ be as in Lemma~\ref{lem:slack}, allowing $\mathbf{a}=\star$ when $j=0$.
Given $\mathbf{a}$, $\OPT_j$ and integers $L\le U$, we can construct in polynomial time a sparse CSP $\cI_{\mathbf{a}}^{(j+1)}[L,U]$ on $O(KN)$ variables such that
\[
    \F(\cI_{\mathbf{a}}^{(j+1)}[L,U])
    =\{\mathbf{x}\in\cR_\F(\mathbf{a},K):
       L\le w^{(j+1)}(\mathbf{x})\le U\}.
\]
Every satisfying assignment of $\cI_{\mathbf{a}}^{(j+1)}[L,U]$ restricts on its first $N$ variables as $\cI$.
\end{lemma}
\begin{proof}
Take $K$ disjoint copies of $\cI$, write $x_i^{(s)}$ for variable $i$ of copy $s$ and impose
\[
    \sum_{s=1}^K x_i^{(s)}=a_i \qquad\text{for each }i\in[N].
\]
The possible values of $\mathbf{x}\defeq(x_1^{(1)},\ldots,x_N^{(1)})$ are precisely $\cR_\F(\mathbf{a},K)$, since the remaining $K-1$ copies together with the column-sum constraints certify that $\mathbf{a}-\mathbf{x}\in(K-1)\F$.

Let $P\defeq 2KN+N+1$. 
By Lemma~\ref{lem:slack} and next bit we reveal, we have
\[
    0\le w^{(j+1)}(\mathbf{x})-2\OPT_j \le 2\bigl(w^{(j)} \mathbf{x})-\OPT_j\bigr)+N \le 2KN+N<P.
\]
Hence $L\le w^{(j+1)}(\mathbf{x})\le U$ holds if and only if
\[
    \bigl(w^{(j+1)}(\mathbf{x})-2\OPT_j\bigr)\bmod P \in [L-2\OPT_j,U-2\OPT_j]\cap[0,P-1].
\]

Partition $[N]$ into a family $\mathcal B$ of at most $\lceil\sqrt N\rceil$ groups, each of size at most $\lceil\sqrt N\rceil$.
Let $\lambda\defeq\lceil\log P\rceil$.
For each group $B\in\mathcal B$, we introduce $\lambda$ new Boolean variables $y_{B,0},\ldots,y_{B,\lambda-1}$ and add the constraint
\[
    \left(\sum_{i\in B}w^{(j+1)}(i)x_i^{(1)}\right)\bmod P     =\sum_{r=0}^{\lambda-1}2^r y_{B,r}.
\]
Thus, the new variables encode the partial sum of each group modulo $P$ in binary.
Finally, we add one constraint
\[
    \left(\sum_{B\in\mathcal B}\sum_{r=0}^{\lambda-1}2^r y_{B,r}-2\OPT_j\right)\bmod P \in [L-2\OPT_j,U-2\OPT_j]\cap[0,P-1].
\]

We compute the interval and reduce the weights and $2\OPT_j$ modulo $P$ during construction.
Thus all new constraints use $O(\log N)$-bit constants and can be evaluated in polynomial time.
We introduce $|\mathcal B|\lambda=O(\sqrt N\log N)$ auxiliary variables.
Each constraint for a group $B$ has arity $|B|+\lambda$, and the final constraint has arity $|\mathcal B|\lambda$.
Hence the total arity is $O(KN)$ and the maximum arity of the new constraints is $O(K+\sqrt N\log N)$.
This gives the claimed sparse CSP.
\end{proof}
\subsection{The algorithm establishing Theorem~\ref{csp}}
Now we can present the main algorithm in Algorithm~\ref{alg:weighted-csp}. We set the following global parameters:
\begin{equation}
    t\defeq\max\{2,\lceil(\log N)^{1/18}\rceil\},
    \qquad b\defeq\lceil N\log(K+1)+\log(12\ell)\rceil.
\end{equation}
Also, recall that $K$ was set to $t^2$.
The algorithm computes integers $\OPT'_0,\ldots,\OPT'_\ell$ and sets $\cA'_0,\ldots,\cA'_{\ell-1}$ where $\cA'_i \subseteq \{0,\ldots,K\}^N$.
We will show that, with constant probability, at the beginning of every iteration $j$ of the outer loop, the following property holds:
\begin{equation}
\colorbox{black!10}{$\displaystyle \mathbf{Inv}_j: \quad 
    \OPT'_j=\OPT_j, \qquad\text{and}\qquad \cA_j\subseteq \bigcup_{\mathbf{a}\in\cA'_j}\cR_\F(\mathbf{a},K), \qquad\text{and}\qquad    \cA'_j\subseteq K\cA_j.$}
\end{equation}
For $j=0$, we omit the last inclusion.
\begin{algorithm}[H]
  \begin{algorithmic}[1]
    \item[] \algcomment{Input: A satisfiable CSP $\cI$, $w:[N]\to\{0,\ldots,2^\ell-1\}$}
    \STATE $\OPT'_0\gets 0$;\quad
           $\cA'_0\gets\{\star\}$\label{line:weighted-init}
    \FOR{$j=0,\ldots,\ell-1$}
      \FOR{$\mathbf{a}\in\cA'_j$}
        \STATE $r_{\mathbf{a}}\gets\min\{r\in\{0,\ldots,N\}:
            \mathtt{sat}(\cI_{\mathbf{a}}^{(j+1)}[2\OPT'_j,2\OPT'_j+r])\}$
            \hfill\algcomment{Lemmas~\ref{thm:unw} and~\ref{lem:membership}}\label{line:offset}
      \ENDFOR
      \STATE $\OPT'_{j+1}\gets 2\OPT'_j+\min_{\mathbf{a}\in\cA'_j}r_{\mathbf{a}}$
        \label{line:optimum}
      \IF{$j<\ell-1$}
          \STATE $\mathcal D\gets\emptyset$
          \FOR{$\mathbf{a}\in\cA'_j$}
             \STATE $\mathcal D\gets\mathcal D\cup
              \mathtt{represent}(\cI_{\mathbf{a}}^{(j+1)}[\OPT'_{j+1},\OPT'_{j+1}+N])$
              \hfill\algcomment{Lemmas~\ref{lem:membership} and~\ref{lem:represent}}\label{line:first-pass}
          \ENDFOR
          \STATE $\cA'_{j+1}\gets\mathtt{compress}(\cI,\mathcal D)$
              \hfill\algcomment{Lemma~\ref{lem:compress}}\label{line:second-pass}
       \ENDIF
    \ENDFOR
    \STATE \textbf{return} $\OPT'_\ell$
  \end{algorithmic}
  \caption{Computing the minimum weight of a satisfying assignment.
    Here $\mathtt{sat}$ denotes the decision test of
    Theorem~\ref{thm:unw}.}
  \label{alg:weighted-csp}
\end{algorithm}
On Line~\ref{line:offset}  we use the subexponential-time algorithm from Lemma~\ref{thm:unw} on the unweighted sparse CSP instance as defined and constructed by Lemma~\ref{lem:membership}. Line~\ref{line:first-pass} creates the sparse CSP instance $\cI_{\mathbf{a}}^{(j+1)}[\OPT'_{j+1},\OPT'_{j+1}+N]$ with Lemma~\ref{lem:membership} and applies an algorithm $\mathtt{represent}$ to it.
Line~\ref{line:second-pass} makes the obtained families small with an algorithm $\mathtt{compress}$. The function of the algorithms $\mathtt{represent}$ and $\mathtt{compress}$ are described in the following lemmas:
\begin{restatable}{lemma}{representlemma}\label{lem:represent}
There is an $O^*\left(2^{O(N(\log t)/t+n/t^8)}\right)$ time algorithm $\mathtt{represent}$ that takes as input a sparse CSP $\cJ$ on $n \geq N$ variables. It outputs a set $\cU\subseteq t\F(\cJ)$ such that
\[
    \Pr\left[\F(\cJ) = \bigcup_{ \mathbf{u} \in \cU } \cR_{\F(\cJ)}(\mathbf{u},t)\right] \geq 1- 2^{-b}.
\]    
\end{restatable}

\begin{restatable}{lemma}{compresslemma}
\label{lem:second-pass}\label{lem:compress}
There is an $O^*\left((|\cD|+1)\cdot 2^{O(N(\log t)/t+N/t^7)}\right)$ time algorithm $\mathtt{compress}$ that takes as input the sparse CSP $\cI$ and a family of vectors $\cD \subseteq t\F$ and outputs a set $\cD' \subseteq t\cD$ such that
\[
    \Pr\left[
    \bigcup_{\mathbf{u}\in\cD}\cR_\F(\mathbf{u},t) \subseteq \bigcup_{\mathbf{u}\in\cD'}\cR_\F(\mathbf{u},K),
    \text{ and }
    |\cD'| \leq O^*\left(2^{O(N(\log t)/t)}\right)
    \right] \geq 1-2^{-b}.
\]
\end{restatable}
We postpone the proofs of these lemmas to the next section and first use them:
\begin{proof}[Proof of Theorem~\ref{csp}]
If $W=0$, we find any satisfying assignment by self-reduction using Theorem~\ref{thm:unw}. Hence assume $\ell\ge 1$.
We use $\min\emptyset\defeq\infty$ and abort if $\OPT'_{j+1}=\infty$ or $\mathtt{compress}$ returns $\bot$. Now we use Algorithm~\ref{alg:weighted-csp} to compute $\OPT'_\ell$ which we show to be equal to $\OPT_\ell$. An actual satisfying assignment that achieves this weight can be found with standard self-reduction.

\paragraph{Correctness.}
Assume that all calls to $\mathtt{represent}$ and $\mathtt{compress}$ meet their guarantees. We prove $\mathbf{Inv}_j$ by induction.
Initially, $\OPT'_0=\OPT_0=0$ and $\cR_\F(\star,K)=\F=\cA_0$.

Suppose $\mathbf{Inv}_j$ holds. 
For $j>0$, every $\mathbf{a}\in\cA'_j$ belongs to $K\cA_j$ and hence satisfies $w^{(j)}(\mathbf{a})\le K(\OPT_j+N)$. 
Thus Lemma~\ref{lem:membership} applies, also for $j=0$ by the convention for $\star$.
We claim that for all $L\le U\le \OPT_{j+1}+N$,
\begin{equation}\label{eq:weighted-interval}
    \bigcup_{\mathbf{a}\in\cA'_j}
    \F(\cI_{\mathbf{a}}^{(j+1)}[L,U])
    =\{\mathbf{x}\in\F:L\le w^{(j+1)}(\mathbf{x})\le U\}.
\end{equation}
For each $\mathbf{a}\in\cA'_j$, by Lemma~\ref{lem:membership}, we have
\[
    \F(\cI_{\mathbf{a}}^{(j+1)}[L,U])
    =\{\mathbf{x}\in\cR_\F(\mathbf{a},K):
    L\le w^{(j+1)}(\mathbf{x})\le U\}.
\]
Since $\cR_\F(\mathbf{a},K)\subseteq\F$, we immediately have
\[
    \bigcup_{\mathbf{a}\in\cA'_j}
    \F(\cI_{\mathbf{a}}^{(j+1)}[L,U])
    \subseteq
    \{\mathbf{x}\in\F:L\le w^{(j+1)}(\mathbf{x})\le U\}.
\]
Conversely, since $U\le \OPT_{j+1}+N$, every $\mathbf{x}$ on the right belongs to $\cA_{j+1}\subseteq\cA_j$ by Lemma~\ref{lem:nested}. 
Hence some $\mathbf{a}\in\cA'_j$ represents it by $\mathbf{Inv}_j$.

By Lemma~\ref{lem:nested}, $2\OPT_j\le \OPT_{j+1}\le 2\OPT_j+N$.
For each $r\in\{0,\ldots,N\}$, setting $L=2\OPT_j$ and $U=2\OPT_j+r$ in~\eqref{eq:weighted-interval}, we obtain
\[
    \bigcup_{\mathbf{a}\in\cA'_j} \F(\cI_{\mathbf{a}}^{(j+1)} [2\OPT_j,2\OPT_j+r]) =\{\mathbf{x}\in\F:2\OPT_j\le w^{(j+1)}(\mathbf{x}) \le 2\OPT_j+r\}.
\]
Thus, the smallest $r$ for which the above union is nonempty is $\OPT_{j+1}-2\OPT_j$, implying
\[
    \min_{\mathbf{a}\in\cA'_j}r_{\mathbf{a}} =\OPT_{j+1}-2\OPT_j.
\]
Since $\OPT'_j=\OPT_j$, Line~\ref{line:optimum} sets $\OPT'_{j+1}=\OPT_{j+1}$.

If $j+1<\ell$, setting $L=\OPT_{j+1}$ and $U=\OPT_{j+1}+N$ in~\eqref{eq:weighted-interval}, we obtain
\[
    \bigcup_{\mathbf{a}\in\cA'_j} \F(\cI_{\mathbf{a}}^{(j+1)}[\OPT_{j+1},\OPT_{j+1}+N]) =\cA_{j+1},
\]
where the equality follows from the definition of $\cA_{j+1}$ and the optimality of $\OPT_{j+1}$.
Since $\cR_\cE(\mathbf{u},t)\subseteq\cR_\F(\mathbf{u},t)$ whenever $\cE\subseteq\F$, Lemma~\ref{lem:represent} gives
\[
    \cD\subseteq t\cA_{j+1}
    \qquad\text{and}\qquad
    \cA_{j+1}\subseteq\bigcup_{\mathbf{u}\in\cD}\cR_\F(\mathbf{u},t).
\]
Lemma~\ref{lem:compress} and $K=t^2$ now imply
\[
    \cA'_{j+1}\subseteq t\cD\subseteq K\cA_{j+1}
    \qquad\text{and}\qquad
    \cA_{j+1}\subseteq
    \bigcup_{\mathbf{a}\in\cA'_{j+1}}\cR_\F(\mathbf{a},K).
\]
This proves $\mathbf{Inv}_{j+1}$.

In round $j = \ell-1$, we keep a vector $\mathbf{a}$ attaining the minimum in Line~\ref{line:optimum}. 
Since $\OPT'_\ell=\OPT_\ell$, the instance $\cI_{\mathbf{a}}^{(\ell)}[\OPT'_\ell,\OPT'_\ell]$ is satisfiable.
Using Theorem~\ref{thm:unw}, we fix its first $N$ variables one at a time while preserving satisfiability. 
By Lemma~\ref{lem:membership}, the resulting assignment is optimal for $\cI$.

\paragraph{Success probability.}
Each iteration makes at most $(K+1)^N$ calls to $\mathtt{represent}$ and at most one call to $\mathtt{compress}$. With independent randomness,
each call fails with probability at most $2^{-b}$ conditional on all previous calls succeeding. 
By a union bound and the choice of $b$, the probability that any call fails is at most
\[
    \ell\bigl((K+1)^N+1\bigr)2^{-b}\le 1/6.
\]

\paragraph{Running time.}
By Lemma~\ref{lem:compress}, $|\cA'_j|=O^*(2^{O(N(\log t)/t)})$ in every iteration. 
By Lemma~\ref{lem:membership}, each constructed CSP has $n=O(Nt^2)$ variables. Since $\sqrt{\log N}=\Theta(t^9)$, each decision test takes $2^{O(N/t^7)}$ time by Theorem~\ref{thm:unw}. We use at most $N+1$ tests per vector in Line~\ref{line:offset} and $N$ more to recover the assignment.

Since $n/t^8=O(N/t^6)$, each call to $\mathtt{represent}$ takes $O^*(2^{O(N(\log t)/t+N/t^6)})$ time by Lemma~\ref{lem:represent}.
This also bounds the total time for all $|\cA'_j|$ such calls in one iteration and hence the size of their combined output $\cD$.
By Lemma~\ref{lem:compress}, the same bound therefore applies to $\mathtt{compress}$. 
Summing over the $\ell$ iterations gives
\[
    O^*\!\left(2^{O(N(\log t)/t+N/t^6)}\right) =O^*\!\left(2^{O\left(\frac{N\log\log N}{(\log N)^{1/18}}    \right)}\right).
\]
If only fair random bits are available, rejection sampling implements each uniform draw in expected polynomial time. 
Stopping after six times the resulting upper bound on the expected running time costs at most $1/6$ in success probability by Markov's inequality. 
Thus the algorithm succeeds with probability at least $2/3$.
\end{proof}

\subsection{The \texttt{represent} subroutine}
\label{sec:passes}\label{sec:first-pass}

Throughout this and the next subsection, put $L\defeq\lceil(t+1)^{N/t}\rceil$. 
We first state three results from the literature used in the proof of Lemma~\ref{lem:represent}.
First, a result from additive combinatorics:
\begin{lemma}[{\cite[Theorem~1.2]{gmr}}]
\label{lem:represent-growth}
Let $A_1,\ldots,A_k \subseteq \mathbb{Z}^d$ be nonempty subsets, where $k\ge 2$. Then
\[
    |A_1+\cdots+A_k|^{k-1}
    \le \prod_{i=1}^k
    \left|\sum_{j\in[k]\setminus\{i\}} A_j\right|.
\]
\end{lemma}
We will also need two relatively standard tools for encoding samplers into CSPs (as done for example in~\cite{ValiantVazirani1986}).
\begin{lemma}[{\cite[Theorem~21]{BIR2026}}]
\label{lem:represent-hash}
For every integer $d\ge 1$, one can construct in time polynomial
in $d$ an arithmetic circuit over $\GF$ of size $O(d)$ and fan-in
two that uses $O(d)$ independent uniform random bits to compute
a function $h':\bits^d\to\bits^{d+2}$. For any distinct
$u,v\in\bits^d$, the values $h'(u)$ and $h'(v)$ are independent
and uniform in $\bits^{d+2}$.
\end{lemma}

\begin{lemma}[{\cite[Lemma~39]{ABBS2022}}]
\label{lem:represent-isolation}
Let $\mathcal{T}\subseteq \mathcal{S}\subseteq\bits^d$ and let $j\ge 0$ be an integer
with $2^j\le |\mathcal{S}|<2^{j+1}$. If $h:\bits^d\to\bits^{j+2}$ is sampled
from a pairwise independent family, then
\[
    \Pr\bigl[
        |\mathcal{S}\cap h^{-1}(\mathbf{0})|=1
        \ \text{and}\ \mathcal{S}\cap h^{-1}(\mathbf{0})\subseteq \mathcal{T}
    \bigr]\ge \frac{|\mathcal{T}|}{8|\mathcal{S}|}.
\]
\end{lemma}

\representlemma*
\begin{proof}[Proof of Lemma~\ref{lem:represent}]
Write $\cE\defeq\F(\cJ)$. Test $\cJ$ for satisfiability using
Theorem~\ref{thm:unw}. If it is unsatisfiable, return $\emptyset$.

Put $M\defeq |t\cE|$. Applying
Lemma~\ref{lem:represent-growth} to $t$ copies
of $\cE$ gives $M^{t-1}\le |(t-1)\cE|^t$. Since
$t\cE\subseteq\{0,\ldots,t\}^N$, we have that
\[
    \frac{M}{|(t-1)\cE|}\le M^{1/t}\le (t+1)^{N/t}\le L.
\]
Thus, for each vector $\mathbf{x}\in\cE$, the set of sums representing
$\mathbf{x}$ is
\[
    T_{\mathbf{x}}\defeq
    \{\mathbf{z}\in t\cE:\mathbf{x}\in\cR_{\cE}(\mathbf{z},t)\}
    =\mathbf{x}+(t-1)\cE,
    \qquad |T_{\mathbf{x}}|\ge M/L.
\]

This implies that a random set of approximately $L$ uniformly and independently sampled elements from $t\cE$ satisfies with good probability the required property $\F(\cJ) = \bigcup_{ \mathbf{u} \in \cU } \cR_{\F(\cJ)}(\mathbf{u},t)$. We cannot efficiently sample uniformly from $t\cE$, but will use a different distribution that still works well enough.

\paragraph{The sampler.}
We show how to sample an element from $t\cE$ using the algorithm
of Theorem~\ref{thm:unw}. Construct a CSP consisting of $t$
disjoint copies of $\cJ$, and let $x_i^{(a)}$ denote the $i$-th
variable of the $a$-th copy. Put $q\defeq\lceil\log(t+1)\rceil$
and $d\defeq Nq$.
For each $i\in[N]$, introduce $q$ new Boolean variables
$z_{i,1},\ldots,z_{i,q}$ and a single constraint enforcing
\[
    \sum_{a=1}^t x_i^{(a)}
    =\sum_{r=1}^q 2^{q-r}z_{i,r}.
\]
Thus, the assignments to the $d$ variables $z_{i,r}$ that
extend to a satisfying assignment are precisely the binary
encodings of the elements of $t\cE$. We identify each such
element $\mathbf{z}$ with its binary encoding.

Next, sample a hash function $h':\bits^d\to\bits^{d+2}$ using
the circuit of Lemma~\ref{lem:represent-hash}. Encode it into the CSP instance as follows: Hardwire the outcome of the $O(d)$ drawn random bits into the arithmetic circuit and identify its input variables
with the variables $z_{i,r}$. For every gate, introduce a new
Boolean variable representing its output and a constraint
enforcing that this variable equals the result of applying
the gate to its two inputs. Writing $\mathbf{y}$ for the output
variables of the circuit, the resulting CSP therefore encodes
precisely the pairs
\[
    (\mathbf{z},\mathbf{y})\in t\cE\times\bits^{d+2}
    \quad\text{such that}\quad
    \mathbf{y}=h(\mathbf{z}).
\]

For $r\in\{0,\ldots,d+2\}$, let $h_r$ denote the restriction
of $h$ to its first $r$ output bits. The sampler finds the
largest $r$ for which the constructed CSP remains satisfiable
after adding the unary constraints
\[
    y_1=\cdots=y_r=0,
\]
and returns any $\mathbf{z}\in t\cE$ satisfying $h_r(\mathbf{z})=\mathbf{0}$.
Such an $r$ and $\mathbf{z}$ can be found by trying all $r$ and with Theorem~\ref{thm:unw} in combination with standard self-reduction.

The algorithm $\mathtt{represent}(\cJ)$ returns the set $\cU$
of vectors $\mathbf{z}$ obtained by running this sampler $8L(N+b)$ times
independently.

\paragraph{Correctness.}
Fix $\mathbf{x}\in\cE$. We show that a single invocation of
the sampler returns an element of $T_{\mathbf{x}}$ with
probability at least $1/(8L)$.

Put $j\defeq\lfloor\log M\rfloor\le d$. Since $h$ is pairwise
independent, so is $h_{j+2}$. Applying
Lemma~\ref{lem:represent-isolation} with $\mathcal{S}=t\cE$
and $\mathcal{T}=T_{\mathbf{x}}$, we obtain that with probability
at least
\[
    \frac{|T_{\mathbf{x}}|}{8M}\ge \frac{1}{8L}
\]
there is exactly one $\mathbf{z}\in t\cE$ satisfying
$h_{j+2}(\mathbf{z})=\mathbf{0}$, and it belongs to
$T_{\mathbf{x}}$. On this event, the sampler finds an
$r\ge j+2$ and therefore necessarily returns this
$\mathbf{z}$.

Since $|\cE|\le 2^N$, a union bound implies that the probability
that some $\mathbf{x}\in\cE$ is not represented by any element
of $\cU$ is at most
\[
    2^N\left(1-\frac{1}{8L}\right)^{8L(N+b)}
    \le 2^N\mathrm{e}^{-(N+b)}\le 2^{-b}.
\]

\paragraph{Running time.}
Each invocation of the sampler makes $O(d)$ satisfiability
queries. Each query has $\Theta(nt)$ variables and total scope
size $O(nt+Nt+d)=O(nt)$, since the circuit has $O(d)$ gates.
All newly introduced constraints have arity at most $t+q$,
so the resulting CSP is sparse.

Since $n\ge N$ and $\sqrt{\log N}=\Theta(t^9)$, the total time
by Theorem~\ref{thm:unw} is
\[
    O^*\!\left(L\,2^{O(nt/\sqrt{\log n})}\right)
    =O^*\!\left(2^{O(N(\log t)/t+n/t^8)}\right).\qedhere
\]
\end{proof}

\subsection{The \texttt{compress} subroutine}
\label{sec:second-pass}

Line~\ref{line:first-pass} of Algorithm~\ref{alg:weighted-csp}
produces one list for each $\mathbf{a}\in\cA'_j$. If we simply
kept their union $\cD$, the number of vectors could grow by a
large factor in every round. 
We show how to replace $\cD$ by a
list whose size bound is independent of $|\cD|$.

In Section~\ref{sec:first-pass} we avoided sampling tuples because this favors sums with many decompositions. Here this bias is useful.
Let $\mathbf{z}\in t\cD$. We observe that $\mathbf{z}$ may have multiple decompositions into $t$ members of $\cD$. 
For any $\mathbf{u}\in\cD$ that occurs in one of these decompositions, every assignment represented by $\mathbf{u}$ is also represented by $\mathbf{z}$.
Recall that $K = t^2$. The following test lets us find all these summands without enumerating the decompositions.

\begin{lemma}\label{lem:completion}
For $\mathbf{u}\in t\F$ and $\mathbf{z}\in K\F$,
\[
    \mathbf{z}-\mathbf{u}\in(K-t)\F
    \quad\Longrightarrow\quad
    \cR_\F(\mathbf{u},t)\subseteq\cR_\F(\mathbf{z},K).
\]
The condition on the left can be tested by one sparse CSP decision
query on $O(KN)$ variables.
\end{lemma}
\begin{proof}
If $\mathbf{x}\in\cR_\F(\mathbf{u},t)$ and the condition holds, then
\[
    \mathbf{z}-\mathbf{x}
    =(\mathbf{z}-\mathbf{u})+(\mathbf{u}-\mathbf{x})
    \in (K-t)\F+(t-1)\F=(K-1)\F.
\]
To test the condition, take $K-t$ copies of $\cI$ and prescribe
the column sums on their first $N$ variables to be
$\mathbf{z}-\mathbf{u}$. This adds $N$ constraints of arity $K-t$.
\end{proof}

\paragraph{The algorithm.}
Let $\mathcal S$ contain the vectors of $\cD$ that still need to
be covered. We sample $t$ vectors independently and uniformly
from $\mathcal S$, add their sum $\mathbf{z}$ to $\cD'$, and
remove every vector in
\[
    \mathcal C_{\mathbf{z}}\defeq
    \{\mathbf{u}\in\mathcal S:\mathbf{z}-\mathbf{u}\in(K-t)\F\}.
\]
Sampling from $\mathcal S$ ensures that $\mathbf{z}\in t\cD$.
In the test for removal we may use arbitrary summands from $\F$,
since we only need to preserve the represented assignments.

\begin{algorithm}[H]
  \begin{algorithmic}[1]
    \item[] \algcomment{Input: The CSP $\cI$ and a set $\cD\subseteq t\F$}
    \STATE $\mathcal S\gets\cD$;\quad $\cD'\gets\emptyset$
    \FOR{$i=1,\ldots,2bL^2$ where $b = \lceil N\log(K+1)+\log(12\ell)\rceil$ and $L = \lceil(t+1)^{N/t}\rceil$}
      \LineIf{$\mathcal S=\emptyset$}{\textbf{break}}
      \STATE Sample $\mathbf{u}_1,\ldots,\mathbf{u}_t$
        independently and uniformly from $\mathcal S$
      \STATE $\mathbf{z}\gets\mathbf{u}_1+\cdots+\mathbf{u}_t$
      \STATE Compute $\mathcal C_{\mathbf{z}}$ using Lemma~\ref{lem:completion}
        \label{line:completion}
      \STATE $\cD'\gets\cD'\cup\{\mathbf{z}\}$;\quad
        $\mathcal S\gets\mathcal S\setminus\mathcal C_{\mathbf{z}}$
        \label{line:remove}
    \ENDFOR
    \LineIf{$\mathcal S\ne\emptyset$}{\textbf{return} $\bot$}
    \STATE \textbf{return} $\cD'$
  \end{algorithmic}
  \caption{$\mathtt{compress}(\cI,\cD)$}
  \label{alg:compress}
\end{algorithm}

\compresslemma*
\begin{proof}[Proof of Lemma~\ref{lem:compress}]
By Lemma~\ref{lem:completion}, every assignment represented by a
vector removed in Line~\ref{line:remove} is represented by the vector
added in the same line. Thus the output has the required coverage
whenever Algorithm~\ref{alg:compress} finishes with $\mathcal S=\emptyset$.

We show that each iteration removes at least a $1/L^2$ fraction of the remaining vectors in expectation. Fix the current nonempty set $\mathcal S$. 
For $\mathbf{z}\in t\mathcal S$, let $p_{\mathbf{z}}$ denote the probability that the sampled $\mathbf{u}_1,\ldots,\mathbf{u}_t$ sums to $\mathbf{z}$. We note that if it is so, then every $\mathbf{u}_i$ belongs to $\mathcal C_{\mathbf{z}}$.
Hence
\[
    p_{\mathbf{z}}\le \left(\frac{|\mathcal C_{\mathbf{z}}|}{|\mathcal S|}\right)^t.
\]
Writing $\mathbf{Z}$ for the random sum from each round of Algorithm~\ref{alg:compress}, we obtain
\[\mathbb{E}\!\left[\frac{|\mathcal{C}_{\mathbf{Z}}|}{|\mathcal{S}|}\right] = \sum_{\mathbf{z}\in t\mathcal S}p_{\mathbf{z}} \frac{|\mathcal{C}_{\mathbf{z}}|}{|\mathcal{S}|} \ge \sum_{\mathbf{z}\in t\mathcal S}p_{\mathbf{z}}^{1+1/t}\]
and applying Jensen's
inequality to $x\mapsto x^{1+1/t}$ with uniform weights on
$t\mathcal S$, we obtain
\[
    \sum_{\mathbf{z}\in t\mathcal S}p_{\mathbf{z}}^{1+1/t}
    \ge |t\mathcal S|^{-1/t}
    \ge \frac{1}{L^2},
\]
where we used $L=\lceil(t+1)^{N/t}\rceil$ and
$|t\mathcal S|\le(K+1)^N\le(t+1)^{2N}\le L^{2t}$.

Let $\mathcal S_i$ denote the remaining set after $i$ iterations,
keeping it empty once it becomes empty. Iterating the conditional
expectation bound gives
\[
    \Pr[\mathcal S_{2bL^2}\ne\emptyset]
    \le\mathbb{E}[|\mathcal S_{2bL^2}|]
    \le|\cD|(1-1/L^2)^{2bL^2}
    \le 2^b\mathrm e^{-2b}\le 2^{-b},
\]
since $|\cD|\le(t+1)^N\le 2^b$ by the choice of $b = \lceil N\log(K+1)+\log(12\ell)\rceil$.

The algorithm adds at most $2bL^2=O^*(2^{O(N(\log t)/t)})$ vectors
to $\cD'$. Each iteration uses at most $|\cD|$ decision queries on
$O(KN)$ variables. By Theorem~\ref{thm:unw}, the total running time is
\[
    O^*\!\left((|\cD|+1)\cdot
    2^{O(N(\log t)/t+KN/\sqrt{\log N})}\right)
    =O^*\!\left((|\cD|+1)\cdot 2^{O(N(\log t)/t+N/t^7)}\right).\qedhere
\]
\end{proof}

\section{Sparsifying the edge set}\label{sec:sparse}
	In~\cite[Lemma 5.1]{kkn} (and the concurrent work~\cite[Theorem 1.2]{alsx}), the authors provide a \emph{sparsification lemma} for TSP. Specifically, they provide a reduction that reduces a general instance to a subexponential number of instances with $O(n \log^2 n)$ edges.
	In this section we refine this lemma such that the reduction outputs $2^{o(n)}$ instances with only $n\cdot r(n)$ edges, for any function $r$ with $\lim_{n\rightarrow \infty}r(n)=\infty$:	
	\begin{lemma}\label{lem:sparse}
		Let $G\defeq (V,E)$ be a directed graph on $n$ vertices with integer edge weights,
		and let $2\le r\le n$ be an integer. In time $O^*(2^{O((n/r)\log r)})$
		we can list subgraphs $G_1,\ldots,G_q$ of $G$ on the same vertex set such that
		\begin{enumerate}[label=\textup{(\roman*)}]
			\item $q\le 2^{O((n/r)\log r)}n^{O(1)}$,
			\item each $G_i$ has $O(nr)$ edges, and
			\item if $G$ has a Hamiltonian cycle, then some $G_i$ contains a minimum
			weight Hamiltonian cycle of $G$.
		\end{enumerate}
	\end{lemma}

A family $\mathcal S\subseteq 2^U$ is \emph{downward-closed} if
$T\subseteq S\in\mathcal S$ implies $T\in\mathcal S$. Write
$\mathcal S_{\le\ell}\defeq\{S\in\mathcal S:|S|\le\ell\}$.
To generate the subgraphs of $G$, we use the \emph{container lemma} from~\cite{kkn} on a suitable family of edge sets.

\begin{lemma}[{\cite[Lemma 3.1]{kkn}}]\label{lem:containers}
Let $\mathcal S\subseteq 2^U$ be downward-closed and let $\ell\ge 1$
be an integer. Suppose $|\mathcal S_{\le\ell}|<d^\ell$ for some $d\ge 1$.
Given a membership oracle for $\mathcal S_{\le\ell}$ taking time $\tau$
per query, we can list in time $\tau d^{2\ell}|U|^{O(1)}$ a family
$\mathcal C$ of fewer than $d^\ell$ subsets of $U$, each of size less
than $2\ell d$, such that each $S\in\mathcal S$ is contained in some
$C\in\mathcal C$.
\end{lemma}

We follow the notation of~\cite[Section 5.1]{kkn}. A \emph{linkage}
$S\subseteq E$ is the edge set of a collection of vertex-disjoint
directed paths of positive length. If $X$, $I$, and $Y$ are the sets
of first, internal, and last vertices of these paths, respectively,
we call $S$ an \emph{$(X,Y)$-linkage through $I$}. Its sets of tails
and heads are
\[
  A\defeq X\cup I,\qquad B\defeq I\cup Y.
\]
Thus $|A|=|B|=|S|$, and $X=A\setminus B$, $I=A\cap B$, and $Y=B\setminus A$.

Notably, every proper subset of a Hamiltonian cycle is a linkage.
We seek a downward-closed family $\mathcal S\subseteq 2^E$ containing every proper subset of a minimum weight Hamiltonian cycle, if one exists.
To run the container lemma in subexponential time, we will pick $\ell\defeq\lfloor n/r\rfloor$.
For this choice of $\ell$, the $n^{O(\ell)}$ time bound for the membership oracle in~\cite[Claim 5.4]{kkn} is too large when $r$ grows slowly.
We therefore use the rank-based approach of Bodlaender, Cygan, Kratsch and Nederlof~\cite{rank} to create a family of linkages $\mathcal S$ with a membership oracle running in time $O^*(2^{O(\ell)})$.

In this section, write $w_{\mathrm{orig}}$ for the original input weights.
As in the remark following~\cite[Lemma 5.1]{kkn}, we fix an ordering $e_1,\ldots,e_m$ of $E$ and use the following perturbed weights to ensure distinct edge sets have distinct weights.
Set
\[
  w(e_i)\defeq 2^m w_{\mathrm{orig}}(e_i)+2^{i-1},\qquad w(S)\defeq\sum_{e\in S}w(e).
\]
Note that every strict comparison under $w_{\mathrm{orig}}$ is preserved, so any Hamiltonian cycle that minimizes $w$ also minimizes $w_{\mathrm{orig}}$.

For disjoint $X,Y$ with $|X|=|Y|>0$, let $\operatorname{pm}(X,Y)$ denote the set of perfect matchings in the complete bipartite graph between $X$ and $Y$.
Following the paths of an $(X,Y)$-linkage~$S$ gives the perfect matching
\[
  M_S\defeq\{\{x,y\}:x\in X,\ y\in Y,\ S\text{ contains a path from }x
                    \text{ to }y\}.
\]
We say that two matchings $P, M \in \operatorname{pm}(X, Y)$ are \emph{compatible} if $P \cup M$ is a single cycle (which is a Hamiltonian cycle on $X \cup Y$).
We take the union as a multigraph, so two copies of the same edge form a cycle.
Recall the bipartite matchings connectivity matrix of~\cite[Section 2.3]{kkn}, defined as
\[
  H_{X,Y}[P,M]\defeq\ind{P\cup M\text{ is a single cycle}}.
\]
We use the following factorization restricted to bipartite matchings.

\begin{theorem}[{\cite[Theorem 3.16]{rank}}]\label{thm:match-factor}
For $|X|=|Y|=k\ge 1$ there are vectors $a_P,b_M\in\GF^{\,2^{k-1}}$
such that $H_{X,Y}[P,M]=a_P^\top b_M$ over $\GF$ for all
$P,M\in\operatorname{pm}(X,Y)$. Each coordinate of either vector can be computed in $k^{O(1)}$ time.
\end{theorem}

For $A,B\subseteq V$ with $|A|=|B|=j$, we define $\mathcal S(A,B) \subseteq 2^E$ by induction on $j$.
Put $\mathcal S(\emptyset,\emptyset)\defeq\{\emptyset\}$.
For $j>0$, set $X\defeq A\setminus B$, $I\defeq A\cap B$, and $Y\defeq B\setminus A$.
If $X=\emptyset$, put $\mathcal S(A,B)\defeq\emptyset$.
Otherwise, consider as candidates all $(X,Y)$-linkages $S$ through $I$ satisfying
\begin{equation}\label{eq:deletions}
  S\setminus\{(u,v)\}\in
  \mathcal S(A\setminus\{u\},B\setminus\{v\})
  \qquad \forall (u,v)\in S.
\end{equation}
Process the candidates in increasing order of $w(S)$.
Include $S$ in $\mathcal S(A,B)$ if $a_{M_S}$ is linearly independent of the vectors kept so far for this pair $A,B$.

Put $\mathcal S\defeq\bigcup_{|A|=|B|}\mathcal S(A,B)$. Since the
vectors have dimension $2^{|X|-1}$ whenever $X\ne\emptyset$, we have
\begin{equation}\label{eq:linkage-size}
  |\mathcal S(A,B)|\le 2^j\qquad\text{for }|A|=|B|=j.
\end{equation}

\begin{claim}\label{cl:down}
The family $\mathcal S$ is downward-closed.
\end{claim}
\begin{proof}
By~\eqref{eq:deletions}, deleting any edge of a member of $\mathcal S$
gives another member of $\mathcal S$. Repeating this proves the claim.
\end{proof}

\begin{claim}\label{cl:canonical}
    Let $H \subseteq E$ be a Hamiltonian cycle of minimum weight $w(H)$.
    Then every proper subset $S \subsetneq H$ belongs to $\mathcal S$.
\end{claim}
\begin{proof}
We proceed by induction on the size of $S$.
The claim holds for $S=\emptyset \in \mathcal S(\emptyset, \emptyset)$.

Every nonempty proper subset $S$ of $H$ is an $(X,Y)$-linkage
through $I$ for some $X,I,Y$. Put $A\defeq X\cup I$ and
$B\defeq I\cup Y$. By induction, every one-edge deletion of $S$
belongs to $\mathcal S$. Thus $S$ satisfies~\eqref{eq:deletions}
and is a candidate for $\mathcal S(A,B)$.

As in the proof of~\cite[Claim 5.2]{kkn}, let $R\defeq H\setminus S$.
The paths of $R$ run from $Y$ to $X$ and have internal vertex set
$V\setminus(X\cup I\cup Y)$. Pairing their endpoints gives a matching
$M_R\in\operatorname{pm}(X,Y)$.
As $S \cup R = H$, the corresponding matchings $M_S$ and $M_R$ are compatible and hence $a_{M_S}^\top b_{M_R}=1$.
To show that $a_{M_S}$ is independent of the vectors $a_{M_T}$ of all previously kept candidates $T$ from $\mathcal S(A, B)$, it suffices to show that $a_{M_T}^\top b_{M_R} = 0$ holds for all such $T$:
If they were linearly dependent, the linearity of $v \mapsto v^\top b_{M_R}$ would imply $a_{M_S}^\top b_{M_R} = 0$.

Let $T$ be an earlier candidate and suppose $a_{M_T}^\top b_{M_R} = 1$.
Then $M_T$ is compatible with $M_R$.
As $T$ is also an $(X,Y)$-linkage through $I$, $T \cup R$ is a Hamiltonian cycle of weight
\[
  w(T)+w(R)<w(S)+w(R)=w(H),
\]
contradicting the choice of $H$ as a minimum weight Hamiltonian cycle.
\end{proof}

\begin{claim}\label{cl:oracle}
Given a $j$-edge set $S$, we can decide whether $S\in\mathcal S$ in $O^*\!\left(2^{O(j)}\right)$ time.
\end{claim}
\begin{proof}
Accept the empty set. Otherwise, check that all in- and outdegrees
in $S$ are at most one and that $S$ has no directed cycle. Reject
if either check fails. Let $A,B$ be the sets of tails and heads of $S$.
Compute $\mathcal S(A',B')$ for all $A'\subseteq A$, $B'\subseteq B$
with $|A'|=|B'|$, in order of increasing cardinality.

For $A'=B'=\emptyset$, $\mathcal S(A', B') = \{\emptyset\}$, and for $A'=B'\ne\emptyset$, $\mathcal S(A', B') = \emptyset$ by definition.
Otherwise, we fix one $u\in A'$ and generate all candidates for $\mathcal S(A', B')$ as follows:
For every $v\in B'$ with $(u,v)\in E$, add $(u,v)$ to each member of $\mathcal S(A'\setminus\{u\},B'\setminus\{v\})$.
Keep a resulting edge set as a candidate if it is a linkage and satisfies~\eqref{eq:deletions} for $(A',B')$.
This generates every candidate, since each has exactly one edge leaving $u$.
Running the greedy independence test in increasing order of weight therefore computes $\mathcal S(A',B')$ exactly.

There are at most $4^j$ table entries and, by~\eqref{eq:linkage-size},
at most $j2^j$ edge sets to check per entry. By
Theorem~\ref{thm:match-factor} each vector has at most $2^j$
coordinates, each computable in polynomial time. Thus the lookups,
sorting, and Gaussian elimination, followed by testing
$S\in\mathcal S(A,B)$, take $O^*(2^{O(j)})$ time in total.
\end{proof}

\begin{proof}[Proof of Lemma~\ref{lem:sparse}]
Recall that $2 \le r \le n$.
Set $\ell\defeq\lfloor n/r\rfloor$ and $d\defeq 36\lceil n/\ell\rceil^2$.
Then $n/(2r)\le\ell\le n/2$ and $d=O(r^2)$. As in the proof
of~\cite[Claim 5.3]{kkn}, we count linkages by their sets of tails
and heads. By~\eqref{eq:linkage-size},
\[
  |\mathcal S_{\le\ell}|
  = \sum_{|A|=|B|\le\ell} |\mathcal S(A, B)|
  \le \sum_{j=0}^{\ell}\binom nj^2 2^j
  \le (2^{\ell+1}-1)\binom n\ell^2
  < d^\ell,
\]
where we used $\binom n\ell\le(\mathrm e n/\ell)^\ell$ in the last step.

Apply Lemma~\ref{lem:containers} with $U\defeq E$ and the family
$\mathcal S$. By Claims~\ref{cl:down} and~\ref{cl:oracle} this takes
$O^*(2^{O(\ell)}d^{2\ell})$ time, since the oracle can immediately
reject sets larger than $\ell$. For every $C\in\mathcal C$ and every
$e\in E$, output the subgraph $(V,C\cup\{e\})$.

To see~\textup{(iii)}, suppose $G$ has a Hamiltonian cycle and let $H$ be one of minimum weight with respect to $w$.
Pick any $e\in H$.
By Claim~\ref{cl:canonical}, $H\setminus\{e\}\in\mathcal S$.
Hence some $C\in\mathcal C$ contains $H\setminus\{e\}$, and the output graph $(V,C\cup\{e\})$ contains $H$, which also minimizes $w_{\mathrm{orig}}$.

We output at most $|E|d^\ell$ subgraphs, each with at most $2\ell d=O(nr)$ edges.
Including the time to output them, the total running time is $O^*(2^{O(\ell)}d^{2\ell}) = O^*(2^{O((n/r)\log r)})$.
\end{proof}

\section{Solving the sparse instances}\label{sec:tour}
In this section we prove Theorem~\ref{tsp}. For this purpose we use a reduction from sparse \tsp{} instances to sparse CSP instances, in which we adapt the method of encoding a tour with a hierarchy of triples from the proof of \cite[Lemma~5.5]{kkn}. We recall this encoding method first:

\paragraph{The reduction from~\cite{kkn}.}
We recall how to read the edges of a tour from that encoding, since
these are the edges to which we must assign weights.
Fix a starting vertex \(v_0\) and set aside the closing edge of the
tour. After replacing one vertex by a forced path if necessary, as described
below, the remaining path has \(2^d\) edges for some integer \(d\).
Recursively divide it into equal halves until each segment has two edges.

Each segment is represented by a triple $(u,v,w)$ which records its first, middle, and last vertex. The two children of this triple represent the segment from $u$ to $v$ and the segment from $v$ to $w$. In particular, a bottom-level triple specifies the two edges $(u,v)$ and $(v,w)$.
The root triple describes the entire path, so if its last vertex
is $t$, the closing edge is $(t,v_0)$.

The encoding fixes a partition of the vertices into groups
$Q_1,\ldots,Q_z$. At level $\ell$, the block indexed by
$(\ell,p,q)$ encodes the selected triples whose middle vertex
lies in $Q_p$ and whose last vertex lies in $Q_q$. The reduction
guesses how many triples are selected in each block. Each way of guessing these counts gives a separate CSP instance in which the Boolean
variables specify which triples are selected. 

There are two important constraints for each group. Consistency constraints ensure that the selected triples
at consecutive levels describe compatible path segments. Other than these, for each group \(Q_h\), a visit constraint \(C'_h\) checks
that every vertex of \(Q_h\) occurs exactly once as a middle
or last vertex of a selected bottom-level triple, except for
\(v_0\), which must occur zero times. 
Thus \(C'_h\) reads
all bottom-level blocks with \(p=h\) or \(q=h\) and ensures that the edges selected have different heads.

The correctness proof of \cite[Lemma~5.5]{kkn} shows that
every Hamiltonian tour has a satisfying encoding in some
listed instance and that every satisfying encoding describes
a Hamiltonian tour whose edges are given by the bottom-level
triples and the closing edge. We use this correspondence to
obtain the following weighted version of the reduction.

\begin{lemma}\label{lem:encode}
Let $G$ have $n$ vertices and $O(nr)$ edges, where
$2\le r\le\log^2 n$. In time
\[
  O^*(2^{O(nr/\log^3 n+n^{2/3}\log^2 n)}),
\]
we can list sparse weighted CSP instances on
$O(n(\log\log n)^2+nr)$ variables such that every satisfying
assignment describes a Hamiltonian cycle of $G$ of the same weight,
and every Hamiltonian cycle of $G$ is described by a satisfying
assignment of some listed instance.
\end{lemma}

\begin{proof}
As in~\cite[Lemma 5.5]{kkn}, we can assume that $n=2^d+1$ by replacing one vertex by a directed path of appropriate length and weight zero.
We continue to write \(n\) for the number of vertices.

Set \(\Delta:=\lceil\log^4 n\rceil\). At each vertex of outdegree
greater than \(\Delta\), guess the outgoing edge of the tour and
delete the other outgoing edges, as in \cite[Lemma~5.5]{kkn}.
Moreover, we also make the corresponding guess at each vertex of \emph{indegree}
greater than \(\Delta\).\footnote{We need this additional degree bound because the constraint for a group will read one indicator for every edge entering the group.} Every tour survives the branch that guesses its
incident edges. Since the graph has \(O(nr)\) edges, we need to make at most \(O(nr/\Delta)\) such guesses.
Therefore we will have at most
\[
  n^{O(nr/\Delta)} = 2^{O(nr/\log^3 n)}
\]
degree branches.

In each branch, construct the CSP instances from the proof of
\cite[Lemma~5.5]{kkn} and introduce one Boolean variable \(x_e\)
for each remaining edge \(e\).  Assign weight \(w(e)\) to
\(x_e\) and weight zero to all other variables. For each group \(Q_h\), we extend the visit constraint \(C'_h\)
to determine the indicators of all edges entering \(Q_h\).
From the bottom-level blocks already read by \(C'_h\), a
selected triple \((u,v,w)\) contributes \((u,v)\) if
\(v\in Q_h\) and \((v,w)\) if \(w\in Q_h\).
The constraint for the group containing \(v_0\) additionally
reads the root block to determine the closing edge.
The index of this block is known from the guessed counts,
since exactly one root block contains a selected triple.
 For each edge \(e\) entering \(Q_h\), we require that \(x_e=1\) if
and only if \(e\) is among the edges just identified, including the
closing edge when \(v_0\in Q_h\). Each edge is checked by the group
containing its head. Hence every satisfying tour encoding extends
uniquely to the new variables, by setting them to the incidence
vector of its tour. Conversely, every satisfying assignment of the
extended instance restricts to a satisfying tour encoding with
exactly those edge indicators. The objective \(\sum_e w(e)x_e\)
therefore gives the weight of the tour.
It remains to bound the size of the extension. The encoding in
\cite[Lemma~5.5]{kkn} uses \(O(n(\log\log n)^2)\) variables. We add
\(O(nr)\) edge indicators. Discard any branch with fewer than \(n\) edges, since it cannot
contain a Hamiltonian cycle. In every remaining branch, the edge
indicators alone give \(N\ge n\).
The resulting number of variables satisfies
\[
  n \le N = O\!\left(n(\log\log n)^2+nr\right).
\]
Each group has at most \(\lceil n^{2/3}\rceil\) vertices. By the
indegree bound, its constraint reads at most
\(|Q_h|\Delta=O(n^{2/3}\log^4 n)\) indicators. Its inherited scope
has size \(O(n^{2/3}\log^2 n)\), and reading the root block, when
needed, adds \(O(\log n)\) variables. The full scope therefore has
size \(O(n^{2/3}\log^4 n)\), at most \(N^{9/10}\) for sufficiently
large \(n\). Each edge indicator occurs in exactly one constraint,
so the total scope size remains \(O(N)\). All the predicates can be evaluated in polynomial time.

Finally, the block-count guesses in \cite[Lemma~5.5]{kkn} give at
most \(2^{O(n^{2/3}\log^2 n)}\) instances per degree branch, each
constructible in polynomial time. Combining this bound with the
number of degree branches leads to the desired running time.
\end{proof}

Now we have all the ingredients needed to prove Theorem~\ref{tsp}.
\begin{proof}[Proof of Theorem~\ref{tsp}]
For sufficiently large \(n\), set
\[
  r\defeq\max\{2,\lfloor(\log n)^{1/36}\rfloor\}.
\]
We first apply Lemma~\ref{lem:sparse} with parameter \(r\) and the original
edge weights \(w\). Now for each listed subgraph, we construct the CSP
instances of Lemma~\ref{lem:encode} and apply Theorem~\ref{csp} to solve
each of these instances. By
Lemma~\ref{lem:encode}, the objective value of a satisfying assignment
is the weight of its encoded tour.

We verify each returned assignment, and then obtain a tour of minimum original
weight among the verified solutions. Indeed, if none is found, then we report that
there is no Hamiltonian cycle. To see the success guarantee, suppose
that \(G\) has an optimal tour \(T^\star\). By Lemma~\ref{lem:sparse},
some listed subgraph contains an optimal tour, and by
Lemma~\ref{lem:encode}, some fixed CSP instance for that subgraph
encodes such a tour. With constant probability, the call to
Theorem~\ref{csp} on this instance returns an optimal assignment.
On this event the algorithm returns a tour of weight \(w(T^\star)\),
regardless of the outcomes of the other calls. If \(G\) has no
Hamiltonian cycle, no returned assignment can yield a feasible solution.

Finally, we bound the running time. By Lemmas~\ref{lem:sparse} and~\ref{lem:encode}, the total number of CSP instances that we construct is bounded by \[
  O^*\!\left(
  2^{O\left(\frac{n\log r}{r}\right)}
  \cdot
  2^{O\left(\frac{nr}{\log^3 n}
  +n^{2/3}\log^2 n\right)}
  \right)
  =
  O^*\!\left(
  2^{O\left(\frac{n\log\log n}{(\log n)^{1/36}}\right)}
  \right),
\]
and all these instances can be constructed within the same
time bound.

Since \((\log\log n)^2=O(r)\), each CSP instance has
\(n\le N=O(nr)\) variables. Thus, by Theorem~\ref{csp},
each instance can be solved in time
\[
  O^*\!\left(
  2^{O\left(\frac{N\log\log N}{(\log N)^{1/18}}\right)}
  \right)
  =
  O^*\!\left(
  2^{O\left(\frac{nr\log\log n}{(\log n)^{1/18}}\right)}
  \right)
  =
  O^*\!\left(
  2^{O\left(\frac{n\log\log n}{(\log n)^{1/36}}\right)}
  \right).
\]
Multiplying the number of instances by the running time per
instance gives the claimed running time.
\end{proof}

\section*{AI Disclosure}
On December 3rd we successfully prompted ChatGPT for an $O^*((2-\eps)^n)$ time algorithm for \tsp{} for some $\eps>0$. The approach had the same outline as the approach from Section~\ref{sec:weighted}, but it was more basic (and did in particular not use the efficient representation idea based on additive combinatorics) and instead used a lot of elements of~\cite{Nederlof2020}. On December 12th we prompted ChatGPT Astra 6.3 and provided it a note on the sub-$2^n$ time algorithm and it gave a deterministic algorithm with running time $2^{O(n \sqrt{(\log^{(5)} n)/(\log^{(4)} n)})}$, where $\log^{(k)}n$ denotes the $k$-iterated logarithm. Afterwards it found a simpler randomized algorithm. Subsequently, we rewrote the proof of this randomized algorithm. 
Access to ChatGPT for research workflows was supported through the OpenAI academic program.

\printbibliography

\end{document}